\documentclass[aip,jmp,amsmath,amssymb,reprint]{revtex4-1} 

\usepackage{amsmath}

\usepackage{amssymb}
\usepackage{graphicx}
\usepackage{lipsum}
\usepackage{multirow}
\usepackage{booktabs} 
\usepackage{color,soul}
\usepackage{comment}
\usepackage{xr}
\usepackage{ulem}

\usepackage{tabularx}
\usepackage{xcolor} 

\usepackage{hyperref}

\makeatletter
\newcommand*{\addFileDependency}[1]{%
  \typeout{(#1)}
  \@addtofilelist{#1}
  \IfFileExists{#1}{}{\typeout{No file #1.}}
}
\makeatother

\newcommand*{\myexternaldocument}[1]{%
    \externaldocument{#1}%
    \addFileDependency{#1.tex}%
    \addFileDependency{#1.aux}%
}
\providecommand{\Newlabel}[2]{}
\providecommand{\newlabelxx}[6]{}
\usepackage{xr}
\myexternaldocument{si}
\begin{document}

                            


\title{Stereodynamics of hydrogen atoms scattering off hydrogen-covered tungsten surfaces}

    \author{Raidel Martin-Barrios}
    \email{raidel.martinbarrios@unibas.ch}
    \affiliation{Univ. Bordeaux, CNRS, Bordeaux INP, ISM, UMR5255, \mbox{F-33400 Talence, France}}
    \author{Ra\'ul Bomb\'in}
    \email{raul.bombin@ehu.eus}
    \affiliation{Centro de F\'{\i}sica de Materiales CFM/MPC (CSIC-UPV/EHU), Paseo Manuel de Lardizabal 5, \mbox{20018 Donostia-San Sebasti\'an, Spain}}

    	\author{Oihana Galparsoro}
    \affiliation{Kimika Fakultatea, Euskal Herriko Unibertsitatea UPV/EHU, \mbox{Donostia-San Sebastián 20018, Spain}}
    \author{Cédric Crespos}
    \affiliation{Univ. Bordeaux, CNRS, Bordeaux INP, ISM, UMR5255, \mbox{F-33400 Talence, France}}
	\author{Pascal Larregaray}
    \affiliation{Univ. Bordeaux, CNRS, Bordeaux INP, ISM, UMR5255, \mbox{F-33400 Talence, France}}
 \date{\today}


\begin{abstract} 
\vspace{1mm}
\section*{Abstract}
We investigate energy transfer during the scattering of H atoms from hydrogen-covered W(110) and W(100) surfaces using quasi-classical molecular dynamics simulations including electronic friction. The effects of incident energy, polar and azimuthal incidence angles, and hydrogen coverage are systematically explored. While increasing coverage suppresses deep scattering on W(110), the more open W(100) surface exhibits broader energy-loss distributions and a non-monotonic coverage dependence. At grazing incidence, low incident energies, and high coverage, a previously unreported reflection channel emerges on W(100), associated with a repulsive potential above the hollow sites and characterized by reduced energy transfer and enhanced reflection probability. The azimuthal incidence angle has only a minor effect on the scattering dynamics while increasing the incident energy helps to discern low-energy contributions in the energy loss spectra. These findings highlight the sensitivity of hydrogen scattering to surface geometry and adsorbate arrangement, underscoring the need for new experiments to validate high-dimensional interatomic potentials.
\end{abstract}
\maketitle






\section{Introduction}

The interaction of hydrogen atoms (H) and molecules with metallic surfaces has been a topic of intense research for decades for its critical role in a wide range of technological applications, including heterogeneous catalysis, hydrogen storage, and plasma-wall interactions in fusion devices.\cite{muino2013dynamics,somorjai2010introduction,usman22,yurum09,sakintuna2007metal,kleyn2006plasma,barabash1999armour,federici2002erosion,federici2003key,roth2009recent,tremblay2009selective,farias2011diffraction,diaz2010reactive,kroes2016quantum,nieto2006reactive,langmuir,haberer,busnengo2008h2} In recent years, there has been renewed interest in understanding the energy transfer processes during H atom scattering, driven by advances in molecular beam experiments and molecular dynamics simulations with electronic friction (MDEF),\cite{bunermann2015electron,bunermann2018,hertl2021random,hertl2022effective,martin2022h,hertl2022Ag,bünermann2021inelastic,kroes2014ab,hertl2023energy,zhu2024mechanistic} in the experimental and theoretical sides, respectively.

The interaction of hydrogen isotopes with plasma-facing materials plays a central role in nuclear fusion systems.\cite{taylor2022hydrogen}.
Tungsten (W) is especially relevant in this context because it exhibits low hydrogen retention, solubility, and permeability compared with other materials. As a consequence, it has emerged as a key metal for building plasma facing components, such as the divertors, in the ITER  fusion reactor.\cite{barabash1999armour,roth2009recent} In that regard, neutral atomic and molecular hydrogen in the~eV energy range are of key importance in the detached plasma regime which is supposed to be used during fusion operations.\cite{taylor2022hydrogen,roth2011hydrogen,lu2014review,yang2010molecular} The investigation of elementary reactions and energy transfer upon scattering of neutral species on tungsten is thus of prime importance. 
  
Recent theoretical studies have highlighted that when H atoms collide with clean W surfaces at incidence energies in the range of a few electronvolts, the translational energy loss is predominantly mediated by electron hole pairs (ehp) excitations due to the efficient coupling between the hydrogen atoms and the delocalized electronic states of the metal. \cite{hertl2021random,martin2022h} Phonon excitations conversely play a minor role because of the important mass mismatch between the hydrogen and tungsten atoms.~\cite{dorenkamp2018hydrogen}

Due to tungsten’s capacity to adsorb hydrogen atoms at the surface at low incident energies, it is essential to understand how energy transfer to the metal evolves with increasing surface hydrogen coverage ($\Theta$). As hydrogen coverage increases, the complexity of the system grows, introducing additional degrees of freedom for energy transfer and modifying the electronic structure of the surface \cite{martin2024specular}.   
From the theoretical point of view, MDEF simulations have emerged as an efficient and robust approach for exploring hydrogen scattering dynamics on pre-covered surfaces. By combining classical mechanics with potential energy surfaces (PES) derived from Density Functional Theory (DFT) calculations, MDEF enables the investigation of high-dimensional systems with manageable computational cost. This methodology effectively captures collision dynamics, offering valuable insights into how hydrogen coverage modifies energy loss distributions, scattering mechanisms, and adsorption probabilities. As such, it remains an indispensable tool for studying systems that are currently out of reach for fully quantum simulations. \cite{Lepetit2011,Muzas2024,Bombin2026}

Among the elementary processes that occur during the collision of a hydrogen atom with a metallic surface (reflection, recombination, absorption, adsorption, etc.)~\cite{petuya2014dynamics,Galparsoro2016}, we focus here on reflection (or atomic scattering). In this process, the incoming atom is scattered back into the gas phase after colliding with the surface. Previous theoretical studies have addressed this problem focusing on a narrow range of specific initial conditions, such as collision energy, incident angle, and hydrogen coverage \cite{martin2022h,martin2024specular,martin2021translational,barrios2023inelastic,hertl2021random}. The aim of this work is to provide a systematic study of the reflection processes covering a wide range of initial conditions that allow us to draw general conclusions on H scattering at H-covered W(110) and W(100) surfaces. 

In the remainder of this article, we first describe the methodology in \textbf{Section II}. \textbf{Section III} presents the main results, focusing on the effects of collision energy, incidence angle, and hydrogen coverage on the scattering process. The main text highlights the most relevant findings, while the complete set of calculations is provided in the Supplementary Information. Finally, \textbf{Section IV} summarizes the main conclusions.

\section{Methodology}

MDEF is used here to investigate the scattering of H atoms from W(110) and W(100) surfaces under various hydrogen coverages, specifically $\Theta$ = 0, 0.25 and 0.75 ML for W(110), and $\Theta$ = 0, 1, and 2 ML for W(100). Quasi-classical trajectories are propagated on a previously developed DFT multi-adsorbate PES based on the PW91 exchange-correlation functional~\cite{Perdew1992} and interpolated using the Corrugation Reduced Procedure (CRP) method (the PES is referred as CRP-PES in the following).\cite{busnengo2000representation} Details regarding the construction and validation of these PESs for the W(110) and W(100) surfaces can be found in prior publications.\cite{petuya2015,Galparsoro2016} 

Energy dissipation due to electron–hole pair excitations is incorporated through the Local Density Friction Approximation (LDFA).\cite{ECHENIQUE1981779,juaristi2008,Alducin2017}
Friction and random forces are included in the equations of motion to account for nonadiabatic couplings between H atoms and the continuum of electronic states in the metal. These forces act independently on each H atom, under the Independent Atom Approximation (IAA), and depend on the local electron density at the hydrogen position, that is approximated using the density of the bare metal.\cite{Alducin2017} Although the random force has a negligible effect on the energy dissipation average over trajectories, it plays a crucial role in correctly reproducing the shape of the translation energy loss spectra.\cite{hertl2021random} The electronic temperature is fixed at 300~K. W atoms are treated as static, consistent with previous studies on clean metals, which show weak coupling to surface phonons for incidence energies on the order of 1 eV. This is attributed to the large mass mismatch between hydrogen and tungsten atoms.\cite{bunermann2018}

\begin{figure}[t]
	\centering
	\includegraphics[width=1.0\linewidth]{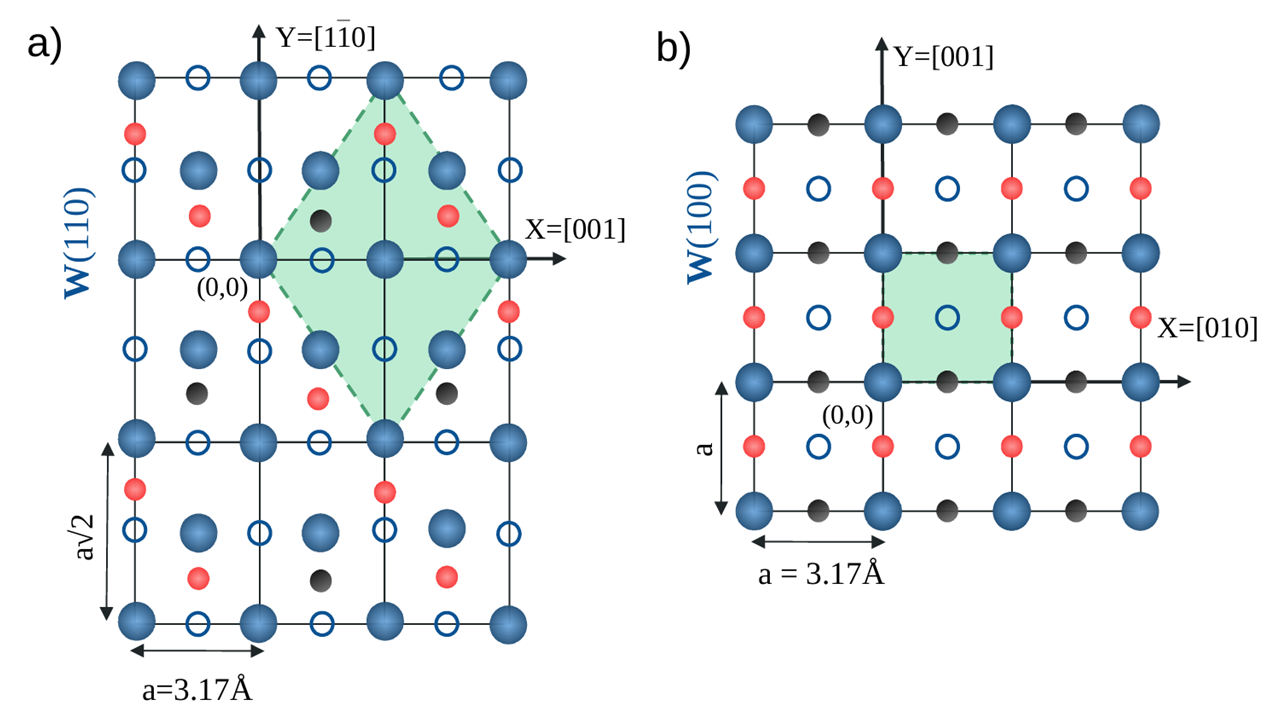}
	\caption{Two-dimensional representation of one fourth of the (6x6) cell for a)W(110) and b)W(100). Surface coverage consists of $\Theta$ = 0.75 and 2 ML with all hydrogen atoms colored in black and red. Without the red dots, surface coverages are $\Theta$ = 0.25 and 1 ML, respectively. The green highlighted areas indicate the (X$_p$,Y$_p$) sampling positions of the projectiles. Tungsten surface atoms are the blue disks while the blue circles are the tungsten 1st sublayer atoms.}
 \label{fig:1}
\end{figure}

As in previous studies, MDEF simulations are carried out using a periodic rectangular or square 6x6 supercell, depending on the (110) or (100) respective symmetries.~\cite{martin2024specular,barrios2023inelastic,martin2021translational} One fourth  of these supercells is displayed in Fig.\ref{fig:1}. The reference frame's origin is located on Top of a tungsten atom, and the X, Y, Z axes are oriented along the [001], [1$\bar{1}$0], and [110] directions for the W(110) surface and the [010], [001], and [100] for the W(100) surface.  The motion of the impinging H atom and all the adsorbates is treated explicitly. Initially, the H-adsorbates are located at their adsorption sites [\textit{threefold hollow} site for W(110) and \textit{bridge} site for W(100)], with their corresponding Zero Point Energy (ZPE). A schematic illustration of the equilibrium positions of the H-adsorbates can be found in Fig.~\ref{fig:1}. Detailed information about the structure and energy of the adsorbed layer can be found elsewhere, \cite{petuya2015,Galparsoro2016} along with the semi-classical procedure used to assign the ZPE to the ad-atoms. \cite{Galparsoro2016, Galparsoro2017,petuya2014dynamics,petuya2014comparative} 

The incident atom (projectile) is initially located in the asymptotic region of the atom-surface interaction potential, specifically at Z$_p$ = 7.0~{\AA} with respect to the W first layer. The initial coordinates (X$_p$, Y$_p$) of the projectile are randomly selected within the surface unit cell highlighted in green in Fig.~\ref{fig:1}, which corresponds to the irreducible surface cell at the highest coverage. 
In order to cover the range of parameters of previous experimental works,\cite{bunermann2015electron} the collision energy is set to E$_i$ = 0.65, 1.30, and 2.75 eV, and the incident polar angle to $\vartheta_i$ = 30$^\circ$, 45$^\circ$, and 60$^\circ$ with respect to surface normal. 
The azimuthal angle is defined with respect to the X axis (see Fig. \ref{fig:1}), and its values are chosen based on the symmetry of the surface structure, $\varphi_i$ = 0$^\circ$, 54.74$^\circ$, 90$^\circ$, and 270$^\circ$ for the W(110) surface, and $\varphi_i$ = 0$^\circ$, 45$^\circ$, and 90$^\circ$ for the W(100) surface. The present work focuses on the description of the translation energy loss distributions (ELD), or equivalently energy loss spectra, upon scattering. The results show that they can be rationalized in terms of the distribution of the first turning points (FTP) positions of scattered hydrogen atoms. The energy loss is computed as the difference between the initial and final H projectile translation energy, $(\textrm{E}_i - \textrm{E}_f)$.  Statistical convergence is ensured by sampling approximately $10^{6}$ trajectories for each of the 189 distinct initial conditions. 

DFT calculations were performed to check the validity of the CRP-PESs at the highest coverage considered. We used the Vienna \textit{ab initio} package (\textsc{VASP})~\cite{Kresse1996} with the model used to build the data to interpolate the PESs. The exchange correlation interaction is described using the PW91~\cite{Perdew1992} functional that is based on the generalized gradient approximation (GGA). The ionic cores are described with the projector augmented wave method (PAW)~\cite{blockl1994,Kresse1999}. Specifically, we use the PAW potentials with six and one valence electrons for W and H, respectively. The Kohn-Sham states are expanded in a plane-wave basis set using as energy cutoffs 400 eV. The Brillouin zone integration is performed with $\Gamma$-centered Monkhorst-Pack~\cite{Monkhorst1976} grids of $4\times4\times1$ special k-points, using a Gaussian smearing of $50$~meV for electronic state occupancies. The structure is initially relaxed with the energy convergence criteria for the electronic and structural optimization being $10^{-6}$ and $10^{-5}$~eV, respectively. The surface is represented by a five-layer-slab to describe the electronic structure of interest, and the cell includes 19.3~\AA~of vacuum to prevent interaction between the periodic images of the slab.

\section{Results and discussion}

In this section, we discuss the ELDs of hydrogen atoms scattering from pristine and hydrogen-covered tungsten surfaces. 
In the main text, we focus on the effects of the collision energy $E_i$, polar incidence angle $\vartheta_i$, and hydrogen coverage $\Theta$ on the ELDs. 
Our calculations reveal that the effect of the incident azimuthal angle $\varphi_i$ is less significant,  therefore, the corresponding results are presented in the Supplementary Information. 
All probability distributions shown below are normalized such that the area under each distribution is proportional to the reflection probability for the corresponding initial conditions.


\begin{figure*}[t!]
	\centering
	\includegraphics[width=1.0\textwidth]{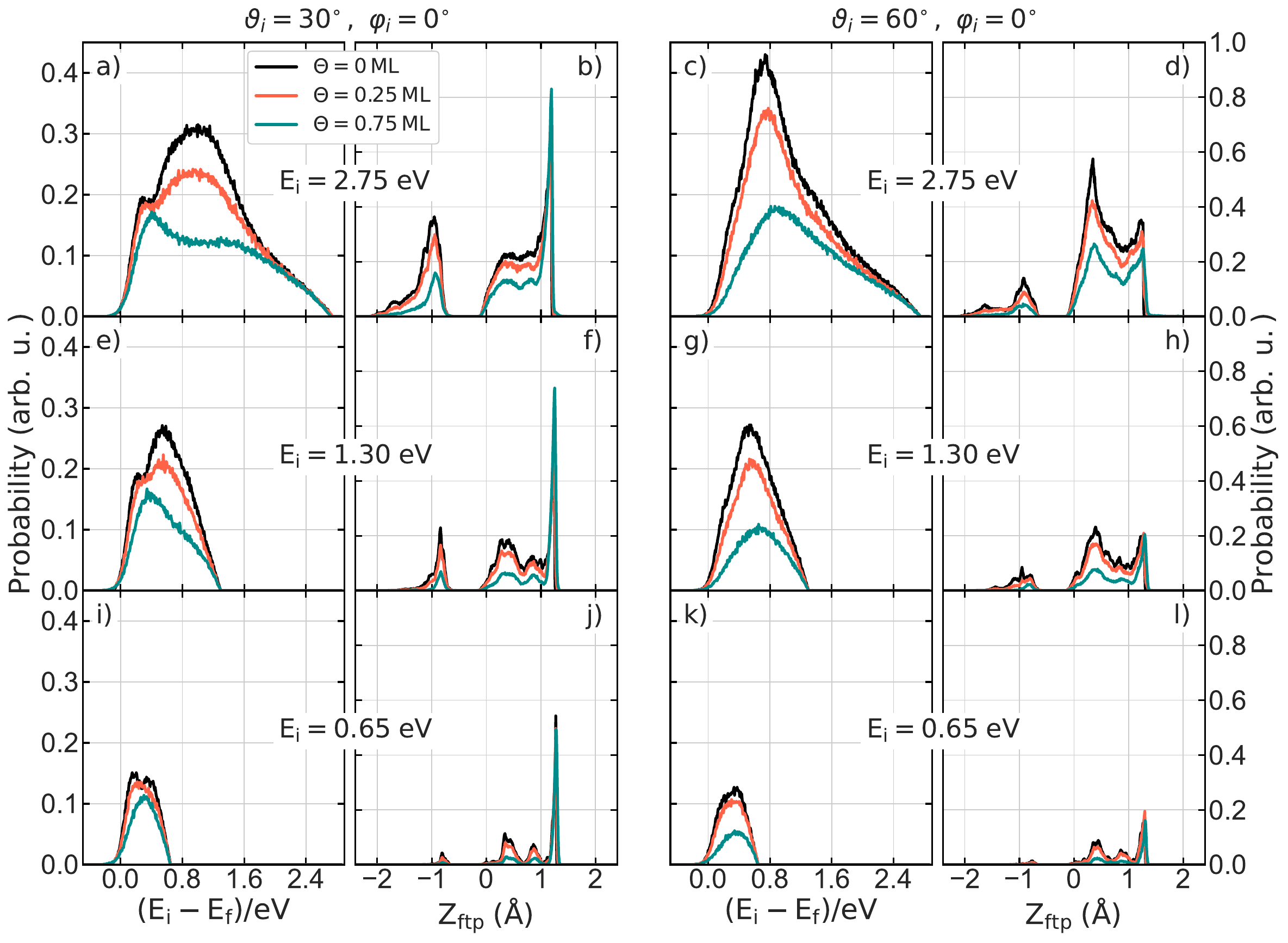}
	    \caption{Energy loss spectra [panels (a), (c), (e), (g), (i) and (k)] and the turning point altitude distribution [panels (b), (d), (f), (h), (j) and (l)]  for hydrogen atoms scattering off W(110) at $\Theta$ = 0, 0.25, and 0.75 ML coverages and  $\textrm{E}_i $=2.75 (top), 1.30 (middle), and 0.65 eV (bottom) incidence energies. Incidence angles are $\vartheta_i = 30^\circ$ and  $60^\circ$ and $\varphi_i = 0^\circ$.}
\label{fig:3}
\end{figure*}

\begin{figure*}[t!]
	\centering
	\includegraphics[width=1.0\textwidth]{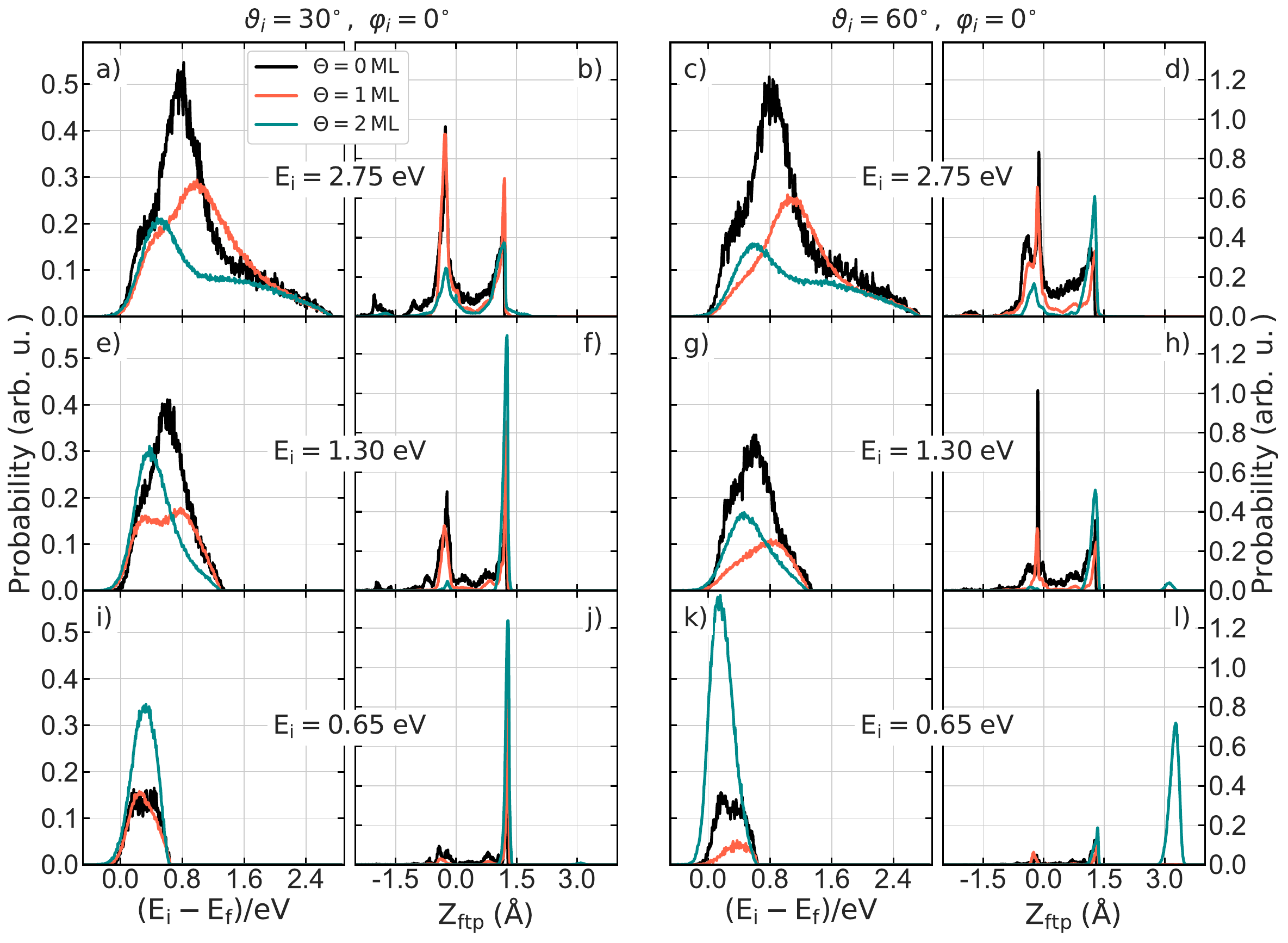}
	    \caption{Same as Fig. \ref{fig:3} but for scattering off W(100).} 
\label{fig:4}
\end{figure*}

\subsection{The W(110) surface}
Figure~\ref{fig:3} displays the ELDs and FTP altitudes ($Z_{\mathrm{FTP}}$), for H atoms scattering from a W(110) surface. 
Results are shown for incident energies $E_i =$ 2.75, 1.30, and 0.65~eV and polar incidence angles $\vartheta_i = 30^\circ$ and $60^\circ$, for each of the three surface hydrogen coverages considered: $\Theta = 0$, 0.25, and 0.75~ML. The incident azimuthal angle is kept fixed at $\varphi_i = 0^\circ$.

We begin by discussing the results for the smaller polar incidence angle, $\vartheta_i = 30^\circ$.
For E$_i=2.75$~eV [Fig.~\ref{fig:3}(a)], the energy-loss spectra exhibit two distinct peaks or contributions at all coverages. 
These peaks can be interpreted in terms of the corresponding altitude distributions shown in Fig.~\ref{fig:3}(b), as discussed in a previous work \cite{martin2021translational}.
The low energy-loss peak is associated with H atoms that bounce off the topmost W atoms, that gives rise to the sharp peak in the FTP distribution.
The broader high contribution, in contrast, arises from H atoms that penetrate deeper into the surface. 
These atoms are scattered either near the \textit{hollow} and \textit{bridge} sites, which are the most attractive surface sites ($0~\textrm{\AA} \leq Z_{\mathrm{FTP}} \leq 1~\textrm{\AA}$), or by subsurface W atoms ($Z_{\mathrm{FTP}} \leq 0~\textrm{\AA}$). 
These differences are explained by the fact that direct reflection from the topmost W atoms involves relatively weak interaction with the surface electron density, resulting in limited energy loss and giving rise to the pronounced peak at $\sim0.3$~eV. In contrast, deeper trajectories and the ones involving multiple rebounds involve stronger interactions with the surface electrons, leading to larger energy losses.

As the coverage increases, the probability of incident atoms to penetrate the surface progressively decreases. This trend can be attributed to enhanced energy transfer to the adsorbates, which consequently increases adsorption.
This behavior is clearly reflected in the pronounced reduction of the higher-energy-loss component, together with the corresponding decrease in the probability of scattering at $Z_{FTP}\lesssim1~\textrm{\AA}$.
The low-energy-loss contribution is comparatively less affected, with its corresponding peak at $Z_{FTP}\approx1.2~\textrm{\AA}$ being almost unchanged, suggesting that reflection from the topmost W atoms is largely unaffected by coverage. 
However, it is worth noting that the position of the low-energy-loss peak shifts from $\sim0.3$~eV for the clean and $\Theta=0.25$~ML surfaces to $\sim0.45$~eV at $\Theta=0.75$~ML, suggesting that the presence of a large coverage of surface H atoms modifies the projectile–surface interaction even at relatively large distances.

At E$_i=1.30$~eV [Fig.~\ref{fig:3}(e-f)], the maxima of the two contributions to the ELD shift towards lower energy losses and begin to merge. For the clean surface, the low-energy-loss peak shifts from $\sim0.3$~eV at E$_i=2.75$~eV to $\sim0.2$~eV, and the higher-energy-loss peak moves from $\sim1.0$ to $\sim0.6$ eV. 
The same trend is observed upon further decreasing the incident energy to E$_i=0.65$~eV [Fig.~\ref{fig:3}(i-j)], where both contributions continue to shift towards lower energy losses. 

The effect of surface coverage follows the behavior identified at E$_i=2.75$~eV. Increasing the coverage to \mbox{$\Theta=0.25$~ML} preferentially suppresses the deeper-scattering trajectories, resulting in a reduction of the higher-energy-loss contribution, while the low-energy-loss peak remains comparatively less affected. This effect is observed at both lower incident energies, although its spectral signature becomes increasingly difficult to isolate as the two contributions overlap more as $E_i$ decreases. At $\Theta=0.75$~ML, an additional effect becomes apparent: the low-energy-loss peak shifts towards higher energy losses due to interactions with the adsorbates. This shift counteracts the displacement towards lower energy losses caused by the decrease in E$_i$ and further increases the overlap between the two contributions. At E$_i=1.30$~eV, the resulting overlap leaves a discernible shoulder associated with the higher-energy-loss contribution, whereas at E$_i=0.65$~eV the overlap is sufficiently strong for the two contributions to merge into a single peak.

Comparing the results of Fig.~\ref{fig:3}(a-b) with those of Figs.~\ref{fig:3}(c-d)  for $E_i=2.75$~eV one can observe that increasing the polar incidence angle from $\vartheta_i=30^\circ$ to $\vartheta_i=60^\circ$ has two main effects.
First, it reduces the penetration probability of hydrogen atoms into the subsurface owing to the lower normal component of their incident kinetic energy, while scattering near surface \textit{hollow} and \textit{bridge} sites becomes more probable.
Second, the contribution to the  scattering probability by reflection onto the topmost W surface atoms ($Z_{\mathrm{FTP}}\approx1.2$~$\textrm{\AA}$) decreases by more than a factor of two for all the coverages considered.
This behavior can be attributed to the larger parallel component of the initial velocity, which enhances the interaction with the surface electron density and the adsorbates. 
Consequently, the two peaks that were observed in the ELD for $\vartheta_i=30^\circ$ broaden and are no longer discernible. Similar trends are observed for E$_i=1.30$~eV [Figs.~\ref{fig:3}(g-h)] and E$_i=0.65$~eV [Figs.~\ref{fig:3}(k-l)]. 
Increasing the coverage reduces the reflection probability, as we have already observed for the $\vartheta_i=30^\circ$ case but this effect is more pronounced for the  $\vartheta_i=60^\circ$ case,  especially at the two lowest E$_i$. This is again understood in terms of the enhanced interaction with the adsorbates resulting from the longer interaction time that takes place as the projectile approaches and gets through the surface region. 
All the above mentioned trends develop progressively from $\vartheta_i=30^\circ$ to $45^\circ$ and $60^\circ$, as shown in top panels of Figs.~S1-S6 in the Supplementary Information.   
Regarding the incident azimuthal angle, Figs.~S1--S6 for the W(110) surface in the Supplementary Information show that,  changing $\varphi_i$ has only a minor effect on the ELDs and $Z_{\mathrm{FTP}}$ distributions. However, a notable exception occurs at $\varphi_i=270^\circ$: for $\Theta=0.75$~ML and the two lowest incident energies, the pronounced reduction in reflection probability observed with increasing $\vartheta_i$ for the other azimuthal orientations is largely absent.

\subsection{The W(100) surface}

Fig.~\ref{fig:4} displays the ELD and FTP altitude distributions for H atoms scattering from W(100). 
Results are shown for incident energies $E_i =$ 2.75, 1.30, and 0.65~eV and polar incidence angles $\vartheta_i = 30^\circ$ and $60^\circ$, for each of the three surface hydrogen coverages considered: $\Theta = 0$, 1, and 2~ML. The incident azimuthal angle is kept fixed at $\varphi_i = 0^\circ$.

The scattering dynamics on W(100) can be rationalized in a similar way as those on W(110), as the ELDs on both surfaces exhibit distinct structures that can be associated with different reflection mechanisms occurring at different heights above the surface. On W(100), the ELD features are primarily attributed to reflection from the topmost W atoms (\(Z_{\mathrm{FTP}}\approx 1.2\,\text{Å}\)) and deeper penetration into the subsurface (\(Z_{\mathrm{FTP}}\leq 0\,\text{Å}\)). In addition, under specific conditions, namely high $\Theta=2$~ML coverage, large incidence angles, and low incident energies, a new reflection pathway emerges at higher altitudes, giving rise to additional structures in the ELDs. 

For $\vartheta_i=30^\circ$ and E$_i=2.75$~eV [Fig.~\ref{fig:4}(a)], the clean surface exhibits a prominent ELD peak centered at $\sim$0.8~eV. 
At $\Theta=1$~ML, the distribution exhibits some structure with a main peak centered at $\sim$1.0~eV and a low energy shoulder around 0.5~eV. 
As the coverage increases to $\Theta=2$~ML, the shoulder gives place to a dominant peak centered at  $\sim$0.5~eV, accompanied by a broad contribution around 1.0~eV. 
These changes are consistent with the corresponding $Z_{\mathrm{FTP}}$ distributions [Fig.~\ref{fig:4}(b)]. 
For the clean surface, reflection from subsurface W atoms dominates the scattering dynamics, 
whereas at $\Theta=1$~ML, the contribution from reflection by the topmost W atoms becomes more significant and starts to compete with that from subsurface atoms. 
At $\Theta=2$~ML, reflection at topmost W atoms becomes the dominant scattering pathway and contributes to increase the total reflection probability.

At E$_i=1.30$~eV [Fig.~\ref{fig:4}(e-f)], the clean surface exhibits a single broad ELD peak centered around 0.7~eV, with a small structure at approximately 0.35~eV (see Fig. S9). The corresponding $Z_{\mathrm{FTP}}$ distribution shows comparable contributions from reflection by the topmost and subsurface W atoms. At $\Theta=1$~ML, the ELD shows a structure with two discernible contributions centered around 0.35 and 0.8~eV. This splitting is accompanied by a reduction in the contribution from intermediate rebound altitudes relative to the clean surface, indicating a suppression of trajectories associated with intermediate energy losses. At $\Theta=2$~ML, reflection from the topmost W atoms accounts for nearly the entire scattering signal, and the ELD is consequently dominated by a single low energy peak centered around 0.35~eV. Thus, increasing coverage strongly favors reflection from the topmost W atoms. 
Consequently, the effect of increasing the coverage is not only to shift the dominant energy-loss feature to lower energies but it also increases the total reflection probability, at odds with what happens in the W(110) surface.

At E$_i=0.65$~eV [Fig.~\ref{fig:4}(i-j)], the scattering dynamics is clearly dominated by reflection from the topmost W atoms for all coverages, as indicated by the corresponding $Z_{\mathrm{FTP}}$ distributions. Accordingly, the ELDs exhibit a single peak centered at approximately 0.35~eV, whose position essentially does not change upon increasing the coverage, at odds to what happens at larger incident energy. 
Remarkably, the overall reflection probability increases by approximately a factor of two at $\Theta=2$~ML compared with the clean surface and $\Theta=1$~ML cases.

The comparison between left and right columns of Fig.~\ref{fig:4} elucidates the effect of increasing the polar angle. 
At an incident energy of~2.75~eV, increasing $\vartheta_i$ from 30$^\circ$ to 60$^\circ$ has a negligible effect on the clean surface. 
When the surface is covered with $\Theta=1$~ML of H, the two dominant scattering channels, direct reflection from the topmost W atoms and scattering from subsurface W atoms, are attenuated. Direct reflection is most strongly reduced by roughly a factor of two, while the other channel shows more modest change. 
On the contrary, at $\Theta=2$~ML coverage, the probability of scattering from the topmost W atoms nearly doubles, whereas contributions from the remaining pathways remain essentially unchanged.

For the clean surface, at E$_i=$1.30~eV, increasing the polar angle $\vartheta_i$ from $30^\circ$ to $60^\circ$ suppresses direct reflection from the topmost W atoms while it promotes scattering from subsurface W atoms, which is reflected in the emergence of a sharp peak in the FTP distribution below $Z=0$.  Correspondingly, the shoulder in the energy‑loss distribution that corresponds to direct scattering is highly reduced. However, the latter effect disappears if one further reduces the energy to $E_i=0.65$~eV due to the low normal component of the incident energy which prevents atoms from penetrating the surface.
For $\Theta=1$~ML coverage, both at $E_i=1.30$ and $0.65$~eV, scattering from the topmost W atoms is strongly attenuated whereas scattering from subsurface sites is only partially suppressed, leading to a single broad peak in the ELD centered near 0.8~eV. 
Finally, at $\Theta=2$~ML coverage, the probability of reflection from the topmost W atoms, previously dominant at $\vartheta_i=30^\circ$, is markedly reduced, causing the main FTP peak, around $Z=1.2$~{\AA} to decrease in intensity. Interestingly, the $\Theta=2$~ML coverage promotes the emergence of a new reflection channel associated with H atoms rebounding at an altitude of approximately 3~\AA\ above the surface. The emergence of this new channel is accompanied by an increase in the ELD at low energies, especially for $E_i=0.65$~eV. 
At the lowest incident energy that we consider, this channel becomes dominant and gives rise to an enhancement in the reflection probability.

The above mentioned phenomenology is also observed for the other azimuthal orientations considered in the W(100) surface (see Figs.~S11--S12 in the Supplementary Information).

\begin{figure}[b!]
	\centering
	\includegraphics[width=1.0\linewidth]{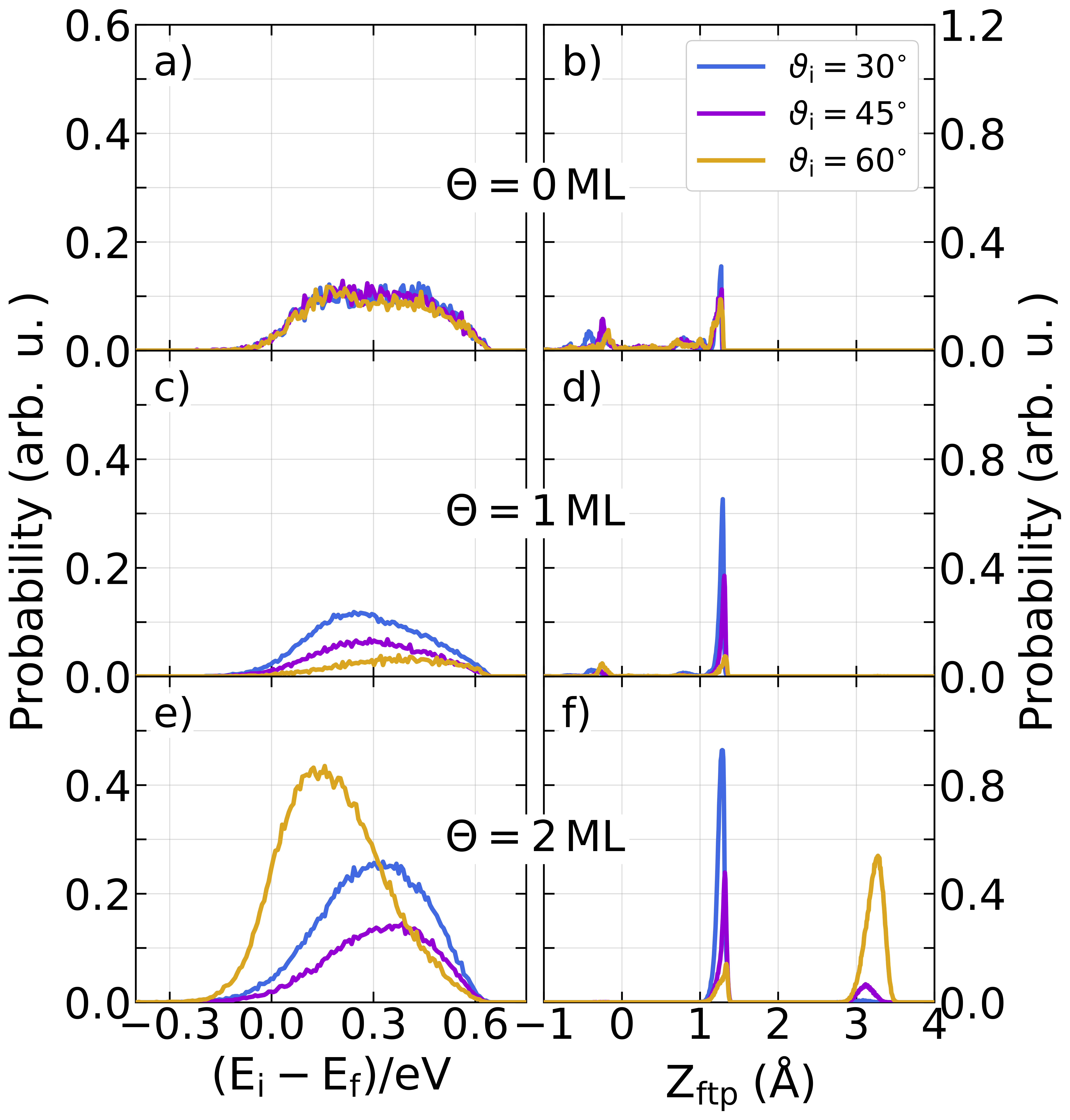}
    	    \caption{Energy loss distributions (left), and first turn point distribution (right), for surface W(100) with coverages of $\Theta=0$ (top), 1 (middle), and 2 ML (bottom) and E$_i=0.65$~eV. Results are shown for three initial incidence angles, $\vartheta_i=30^\circ$, $45^\circ$, and $60^\circ$, as indicated in the legend.}
 \label{fig:5}
\end{figure}

\begin{figure}[t!]
	\centering
	\includegraphics[width=1.0\linewidth]{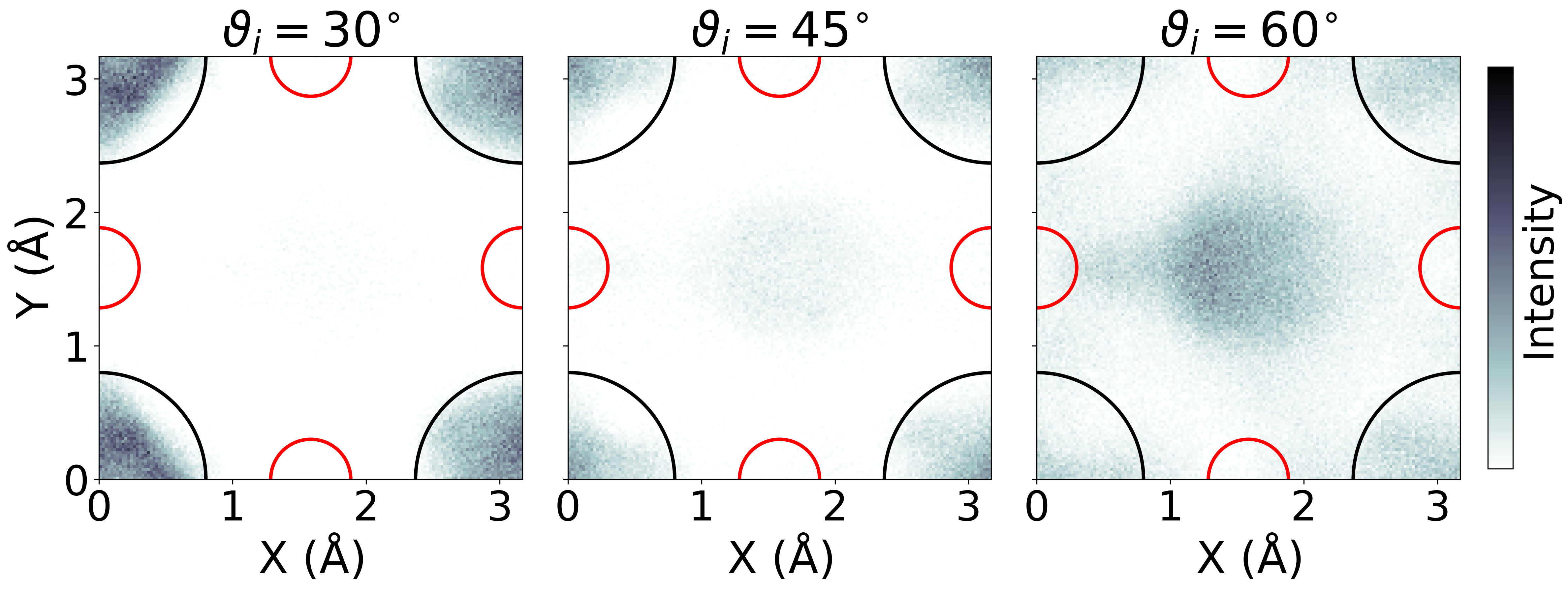}
	    \caption{Spatial distribution of FTP positions in the $XY$-plane within a single surface unit cell for incidence angles $\vartheta_i = 30^\circ$, $45^\circ$, and $60^\circ$ (from left to right) for the W(100) surface with $\Theta=2$~ML. 
        The two-dimensional histograms represent the intensity of the FTP positions projected onto the $XY$ plane. Black circles denote W atoms in the first surface layer, whereas red circles indicate adsorbed H atoms. The color bar gives the intensity of the spatial distribution. The incident energy and azimuthal angle are fixed to $E_i = 0.65$~eV and $\varphi_i=0^\circ$.}
 \label{fig:6}
\end{figure}

To gain further insight into the origin of this new low energy scattering channel in the W(100) surface and its dependence on the incidence conditions
we examine the scattering dynamics of H atoms on W(100) for the three coverages at three values of the polar angle $\vartheta_i=30^\circ$, $45^\circ$, and $60^\circ$ 
at a fixed azimuthal angle of $\varphi_i=0^\circ$ and for an incident energy $E_i=0.65$~eV.
Fig.~\ref{fig:5} shows the corresponding ELDs (left column) and $Z_{\mathrm{FTP}}$ distributions (right column). 
As we have commented in the discussion of Fig.~\ref{fig:4}, for the clean W(100) surface, increasing the polar angle does not play a significant role in the ELD, while at $\Theta=1$~ML the main effect is a reduction of the reflection probability as $\vartheta_i$ increases [cf. Fig.~\ref{fig:5}(a)-(d) with Fig.~\ref{fig:4}].
More interestingly, for $\vartheta_i\geq45^\circ$, a reflection channel at $Z_{\mathrm{FTP}}\approx3.2$~{\AA} emerges. As shown in Fig.~\ref{fig:5}f), this mechanism of reflection becomes dominant for the largest $\vartheta_i$ considered and its contribution is enough to enhance the total reflection probability as shown in Fig.~\ref{fig:5}e).
This new scattering channel is absent for all the values of the polar angle that we consider for both the clean and $\Theta=1$~ML coverage surface.

The origin of such low energy reflection channel can be understood in terms of the corrugation of the PES at large distances from the surface. 
To that aim, in Fig.~\ref{fig:6} we examine the $XY$ distributions of the first turning points under the same incidence conditions of Fig.~\ref{fig:5}. 
At $\vartheta_i=30^\circ$, the rebound positions are concentrated around the W atoms in the topmost layer. 
As the polar angle increases to $45^\circ$, a new contribution emerges in the \textit{fourfold hollow} sites, becoming more pronounced at $\vartheta_i=60^\circ$. This trend is consistent with the one of the $Z_{\mathrm{FTP}}$ distributions in Fig.~\ref{fig:5}, which show an increasing contribution from rebounds at approximately 3.2~\AA\ above the surface. Taken together, these results indicate that, at high coverage and grazing incidence, the scattering dynamics are increasingly influenced by the smooth corrugation of the potential landscape above the \textit{hollow} sites at large distances.

\begin{figure}[h!]
	\centering
	\includegraphics[width=1.0\linewidth]{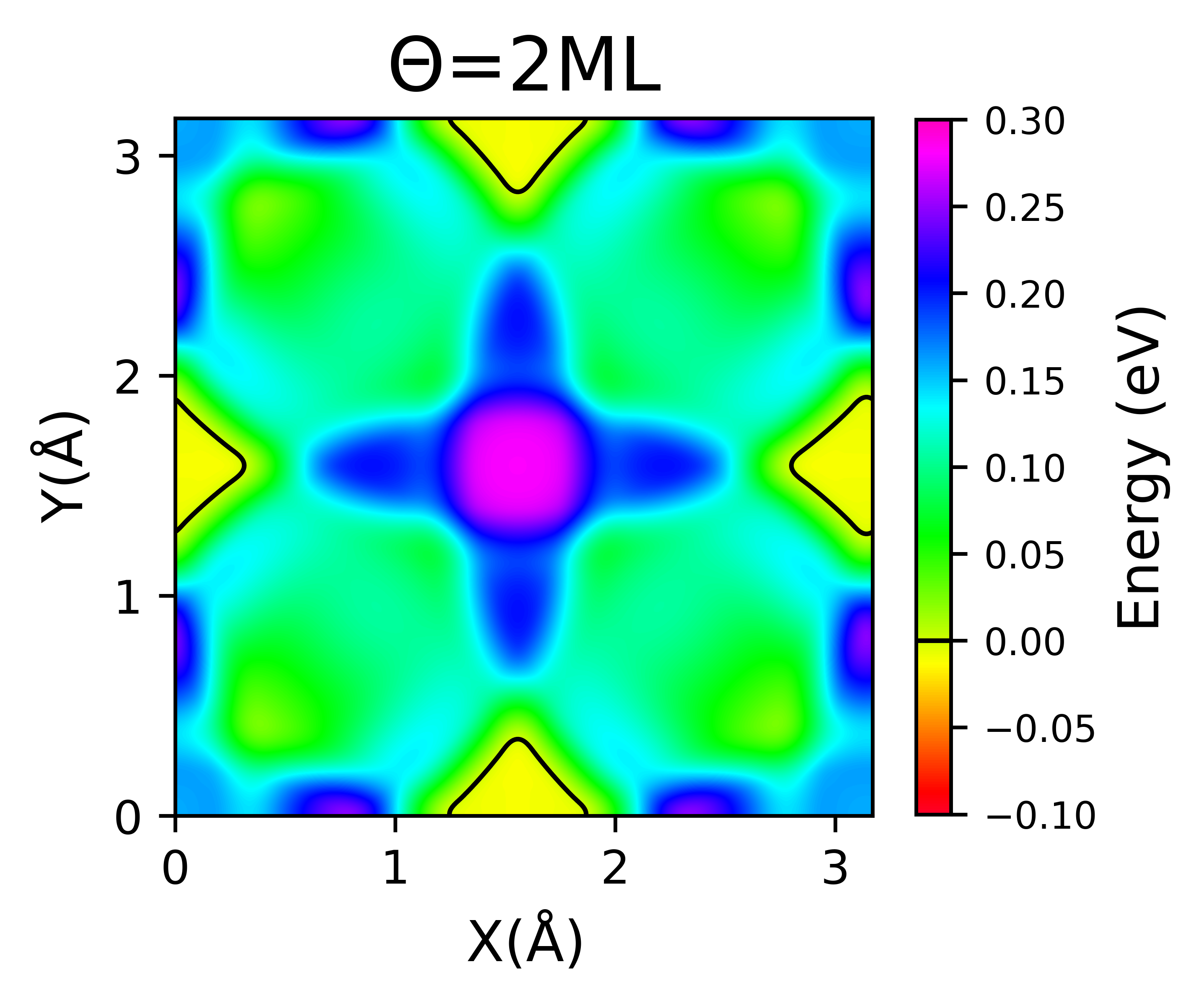}
	    \caption{Two-dimensional CRP-PES cut in the $XY$-plane at $Z_p=3.2$~\AA\ in a single W(100) surface unit cell for a hydrogen coverage of $\Theta=2$ ML. The color scale represents the potential energy in eV. The black solid line indicates the zero-energy contour.}
 \label{fig:7}
\end{figure}

To investigate the origin of this scattering channel, Fig.~\ref{fig:7} shows a two-dimensional $XY$ cut of the CRP-PES for the $\Theta=2$~ML case, with the H adsorbates fixed at their equilibrium bridge positions. $Z_p$ is fixed at $3.2$~\AA, corresponding to the height at which the low-energy reflection channel emerges. The most remarkable feature of the potential-energy landscape is a repulsive maximum larger than 0.3~eV located above the \textit{fourfold hollow} sites.
The fact that reflection at this repulsive potential becomes important for large incident polar angles can be understood considering the normal component of the incident kinetic energy, E$_{i,\perp}=$ E$_i\cos^2\vartheta_i$, which decreases as the polar angle increases. For E$_i=0.65$~eV, E$_{i,\perp}$ decreases from 0.49~eV at $\vartheta_i=30^\circ$ to 0.33~eV at $45^\circ$ and 0.16~eV at $60^\circ$. At $60^\circ$, the normal kinetic energy falls below the estimated repulsive potential, preventing incoming H atoms from overcoming the repulsive potential above the hollow sites and reaching the underlying W layer along these trajectories. Consequently, H atoms are reflected by the repulsive potential associated with the adsorbate overlayer, giving rise to the additional scattering channel characterized by first turning points at $Z_p\approx3.2$~\AA. This mechanism explains why the contribution from this channel becomes dominant at high coverage and large polar angles.

\begin{figure}[t!]
	\centering
	\includegraphics[width=1.0\linewidth]{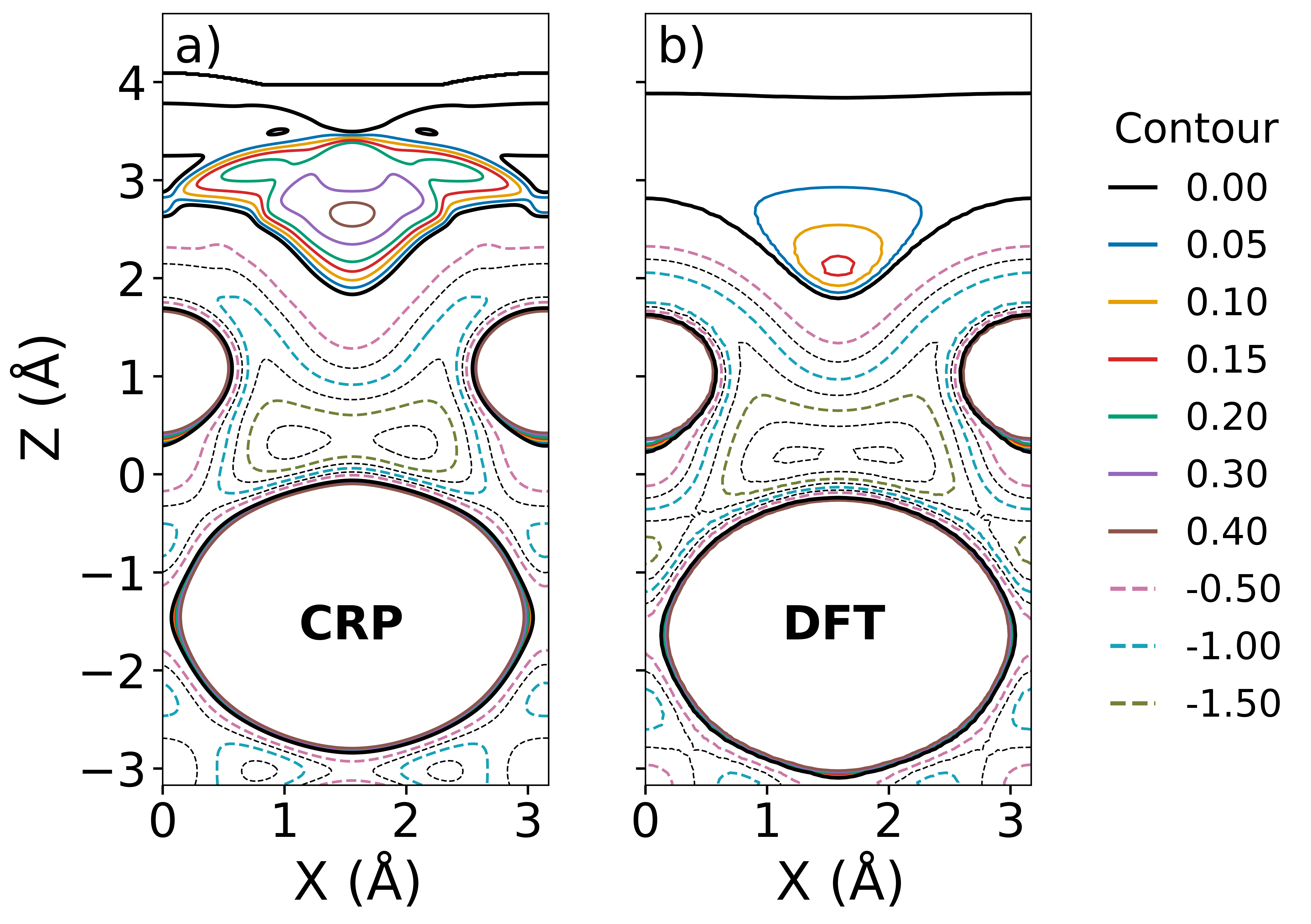}
	    \caption{Comparison of two-dimensional cuts of the potential energy surface in the $\mathrm{X}$-$\mathrm{Z}$ plane obtained from (a) the corrugation-reducing procedure (CRP) and (b) density functional theory (DFT) calculations. Solid and dashed lines represent positive and negative energies, respectively, while the zero-energy contour is highlighted by a thick black line. Selected energy levels are distinguished by different colors, consistently applied to both panels, as indicated in the legend. The other negative-energy contours are separated by  0.25 eV. All energy values are given in eV.}
 \label{fig:2}
\end{figure}

The predictive character of the above results relies on the accuracy of the PES used to describe the H--W(100) interaction. Thus, we compare the CRP-PES at high coverage, with reference DFT calculations by examining two-dimensional ($X,Z$)-cut at $Y=a/2$ plane in Fig.~\ref{fig:2}. 
The two descriptions show good qualitative agreement across the configuration-space region examined. In particular, both reproduce the repulsive feature above the \textit{fourfold hollow} sites, supporting its identification as a key feature of the PES that can underlie a low-energy reflection channel. However, it is worth noting that remarkable differences in the prediction of the magnitude and extension emerge between the two approaches. Consequently, although the CRP-PES captures the qualitative characteristics of the repulsive region, the precise repulsive potential and its quantitative influence on the reflection probabilities should be interpreted with caution. 
If such a repulsion is weak, quantum dynamics might be required to accurately simulate scattering because of the possible influence of pure quantum effects such as tunneling~\cite{Bombin2026}. A thorough investigation of this repulsive structure, including the influence of the density functional thus seems mandatory.

Let us remark that the trends described for H scattering off W(100) do not always evolve progressively with either increasing surface coverage or incidence angle. Instead, the response depends sensitively on the specific combination of $\Theta$, $\vartheta_i$, and $\varphi_i$, as illustrated in Figs.~S7--S12 of the Supplementary Information.

\section{Conclusion}

A systematic MDEF study was performed using a DFT‑derived CRP‑PES to model the scattering of H atoms from clean and hydrogen‑covered W(110) and W(100) surfaces.  The simulations spanned incident energies of $0.65$–$2.75$~eV, polar angles of $30^{\circ}$–$60^{\circ}$, azimuthal angles dictated by surface symmetry, and coverages $\Theta = 0$–$2\,$ML.

For both W(110) and W(100), the energy-loss spectra can be rationalized in terms of the rebound-altitude distributions. The low-energy-loss features are associated with the direct reflection of H atoms from the topmost W atoms whereas the higher-energy peaks arise from deeper penetration into \textit{hollow}, \textit{bridge}, or subsurface sites. However, the scattering dynamics differ markedly between the two surfaces as the H coverage increases. For W(110), increasing the coverage reduces the absolute reflection probability. In particular, the probability of deep scattering is suppresses which reduces the high-energy component, while the contribution from top-atom reflection remains essentially unchanged.  
In contrast, in the W(100) surface the coverage dependence is not strictly monotonic as the scattering dynamics is highly influenced by both the symmetry of the adsorbate arrangement and the incidence angle. 

Another important, related, difference between the scattering dynamics on the two surfaces concerns their dependence on the polar incidence angle. For W(110), increasing the polar incidence angle reduces the contribution from top-atom reflection by more than a factor of two and leads to the merging of the two energy-loss peaks, particularly at higher coverages. For W(100), however, the effect of increasing the polar incidence angle is more intricate. 
At large polar incidence angles and low incident energies, a new scattering channel emerges, associated with reflection from a repulsive potential located at $Z=3.2$~\AA above the \textit{hollow} sites. This channel becomes dominant at a coverage of $\Theta=2$~ML and for large $\vartheta_i$ values, accounting for the enhanced reflection probability. Moreover, increasing the incident energy helps to resolve the spectral signatures of the low-energy contributions to the energy-loss distributions for both surfaces. Finally, we find the effect of azimuthal incident angle is minor in all the cases considered.

The MDEF framework, combined with the CRP‑PES, provides an efficient and reliable description of H scattering on pre‑covered W$(110)$ and W$(100)$ surfaces.  The identified trends--coverage‑dependent suppression of deep scattering, angular control of penetration depth, and the decisive role of adsorbate symmetry--offer a solid basis for interpreting experimental energy‑loss spectra and for gaining a deeper understanding of this elementary scattering process. However, the predictive power of these results hinges on the quality of the underlying potential. Direct comparison of the CRP-PES with reference DFT calculations at 2 ML confirms good qualitative agreement, both capturing the repulsive feature above the \textit{fourfold hollow} sites that underpins the new reflection channel. However, quantitative differences in the magnitude and spatial extent of this repulsion remain, and a deeper investigation of PES accuracy at high coverage, including the role of the density functional, is therefore essential to firmly anchor the predictions.

\begin{acknowledgments}
The authors acknowledge funding from the University of Bordeaux,
the CNRS, and the Transnational Common Laboratory
QuantumChemPhys: Theoretical Chemistry and Physics at the
Quantum Scale. The DALTON ANR
project (ANR-22-CE30-0013) is also acknowledged. O.G. acknowledges financial support
by the Gobierno Vasco-UPV/EHU Project No. IT2032-26 and
by the Spanish MCIN/AEI/10.13039/501100011033 (Grant No. PID2022-140163NB-I00). 
R. B. acknowledges funding through the Fellows Gipuzkoa 2026 grant (2026-FELL-000015-01) 
from the Department of Economic Promotion and Strategic Projects of the Provincial Council of Gipuzkoa and through  ADAGIO (Advanced ManufacturIng Research Fellowship Programme in the Basque – New Aquitaine Region) 
MSCA COFUND Post-Doctoral fellowship programme (Grant agreement No. 101034379). 
Computer time was provided by
the Pole Mod\'elisation HPC facility of the Institut des Sciences
Mol\'eculaires (UMR 5255), the MCIA
(M\'esocentre de Calcul Intensif Aquitain) and the Donostia International Physics Center (DIPC) Supercomputing Center. \\
\end{acknowledgments}







\noindent\textbf{References}
\bibliographystyle{unsrt}
\bibliography{bibli_stereo.bib}

\end{document}